\documentclass[10pt,a4paper]{article}
\usepackage[T1]{fontenc}
\usepackage[utf8]{inputenc}
\usepackage{mathptmx}
\usepackage[scaled=0.9]{helvet}

\usepackage[a4paper,margin=22mm,top=24mm,bottom=24mm]{geometry}
\usepackage{amsmath,amssymb,bm}
\usepackage{graphicx}
\usepackage{booktabs,multirow,array}
\usepackage[font=small,labelfont=bf,labelsep=period]{caption}
\usepackage[labelformat=simple,font=small]{subcaption}

\usepackage{float}
\usepackage[section]{placeins}
\usepackage[super,sort&compress,numbers]{natbib}
\usepackage{enumitem}
\usepackage{xcolor}
\usepackage{titlesec}
\usepackage[colorlinks=true,allcolors=blue!50!black]{hyperref}
\usepackage{microtype}
\titleformat{\section}{\sffamily\bfseries\Large}{\thesection}{0.6em}{}
\titleformat{\subsection}{\sffamily\bfseries\normalsize}{\thesubsection}{0.6em}{}
\titleformat{\subsubsection}[runin]{\sffamily\bfseries\small}{}{0pt}{}[.]
\titlespacing*{\section}{0pt}{3.0ex plus .5ex}{1.0ex}
\titlespacing*{\subsection}{0pt}{2.2ex plus .4ex}{0.6ex}
\titlespacing*{\subsubsection}{0pt}{1.4ex plus .3ex}{0.6em}
\setlist[enumerate]{leftmargin=1.7em,itemsep=0.2ex,topsep=0.6ex}
\setlist[itemize]{leftmargin=1.5em,itemsep=0.2ex,topsep=0.6ex}

\newcommand{\ket}[1]{|#1\rangle}

\newcommand{\braket}[2]{\langle #1|#2\rangle}
\newcommand{\ketbra}[2]{|#1\rangle\!\langle #2|}
\newcommand{\Q}{\mathrm{QBER}}
\newcommand{\IR}{I_R}
\newcommand{\D}{\mathcal{D}}
\newcommand{\erf}{\operatorname{erf}}
\newcommand{\sgn}{\operatorname{sgn}}

\newcommand{\gz}{\gamma_0}
\newcommand{\eo}{\varepsilon_1}
\newcommand{\et}{\varepsilon_2}
\newcommand{\Usp}{\hat U_{\rm sp}}
\newcommand{\Id}{\mathbb{I}}

\newcommand{\panel}[2][0.325]{\begin{subfigure}[t]{#1\textwidth}\centering\includegraphics[width=\linewidth]{#2}\caption{}\end{subfigure}}

\makeatletter
\newcommand{\panl}[2]{\begingroup\edef\@currentlabel{\thefigure(#2)}\label{#1}\endgroup}
\makeatother

\begin{document}

\begin{flushleft}
{\sffamily\bfseries\LARGE Spatial Attack on Decoherence-Assisted Quantum Key Distribution\par}
\vspace{2.5ex}
{\sffamily\large Omid Yahyayi Monem$^{1}$ and Hosein Mohammadzadeh$^{1,*}$\par}
\vspace{1ex}
{\small $^{1}$Department of Physics, University of Mohaghegh Ardabili, P.O. Box 179, Ardabil, Iran\\
$^{*}$Corresponding author: mohammadzadeh@uma.ac.ir\par}
\end{flushleft}

\begin{abstract}
Decoherence-assisted quantum key distribution couples the polarization of each photon to its transverse position with a tunable beam displacer. The receiver undoes the coupling and observes no extra errors, whereas an eavesdropper who attacks the polarization with an entangling probe gains less information than in standard BB84. We show that the same coupling writes the rectilinear-basis bit onto the transverse position of the photon. We propose a knife-edge entangling probe that acts only on the spatial degree of freedom, and derive the quantum bit error rate and R\'enyi information of this spatial attack and of its combination with the polarization probe. The spatial probe gains information without causing errors in the rectilinear basis, and the information of any purely spatial attack obeys a duality relation between path distinguishability and coherence. At a fixed error rate, the eavesdropper's worst-case information is smallest at a displacement of about half the beam waist. The protocol was originally evaluated only against polarization attacks. The results show that it retains a security advantage over standard BB84 against the knife-edge spatial attack, both on its own and in combination with a polarization attack. This advantage, however, is smaller than when only the polarization attack is considered.  
\end{abstract}

\section{Introduction}
\label{sec:intro}

Quantum key distribution (QKD) lets two distant parties, Alice and Bob, establish a secret key whose secrecy rests on the laws of quantum mechanics rather than on computational assumptions~\cite{bennett1984,gisin2002,scarani2009}. Any attempt by an eavesdropper, Eve, to gain information about non-orthogonal quantum states disturbs them, and the disturbance appears as an increase of the quantum bit error rate (QBER) measured by the legitimate parties. In the protocol of Bennett and Brassard of 1984 (BB84)~\cite{bennett1984}, a secret key can be distilled against the most general attacks as long as the QBER stays below about $11\%$~\cite{shor2000,renner2005}. Real implementations, however, depart from the idealized model on which such proofs are built. Their practical security depends as much on the degrees of freedom that the security model leaves out as on those it includes~\cite{lo2014,xu2020,pirandola2020}. Side channels in the spatial, spectral and temporal modes of the photons are a recurring example: whenever one of these modes is correlated with the encoded bit, it can be read without touching the degree of freedom that carries the encoding~\cite{nauerth2009,lamaslinares2007}. Recent studies have highlighted the importance of accounting for implementation-dependent vulnerabilities and information leakage in practical quantum key distribution (QKD) systems. In particular, security analyses have demonstrated that information leakage from imperfect sources can compromise security assumptions, while systematic evaluations of commercial QKD systems have revealed practical implementation vulnerabilities. More recently, realistic attacks exploiting optical damage and state-discrimination strategies have further emphasized the need to account for imperfections in practical QKD implementations~\cite{wang2021leaky,sajeed2021security,sushchev2025vulnerabilities}.

Among the individual attacks on BB84, in which Eve interacts with each photon separately, the entangling-probe attack has been studied in particular detail. The optimal individual attack was identified in Refs.~\citenum{fuchs1997,slutsky1998}. It was later shown that this attack can be realized with a single controlled-NOT (C-NOT) gate between Alice's photon and a probe qubit kept by Eve~\cite{brandt2005}, and the resulting probe was analysed and physically simulated with single-photon two-qubit quantum logic~\cite{shapiro2006,kim2007}. The figure of merit in these works is the R\'enyi information that Eve obtains about the error-free sifted bits as a function of the QBER she causes, because this quantity determines how much the key has to be shortened by privacy amplification~\cite{bennett1995,lutkenhaus2000}.

Decoherence is normally harmful in QKD, since it raises the QBER. Sabogal et al.~\cite{sabogal2025} recently proposed and demonstrated a scheme in which a controlled amount of decoherence becomes a resource. Alice sends her polarization qubit through a polarizing tunable beam displacer~\cite{salazar2015,urrego2018}, which shifts the horizontal and vertical components in opposite transverse directions by a distance $d$. For anyone who does not resolve the transverse position, this displacement acts as a dephasing channel on the polarization. Bob applies the inverse displacement and recovers the state, so that the legitimate parties see no additional errors. An entangling probe that acts on the polarization between the two displacers, however, interacts with a dephased qubit, and the information it gains in the diagonal basis decreases with the strength of the dephasing. For strong dephasing the total R\'enyi information of Eve is halved~\cite{sabogal2025}. The security advantage of this protocol over standard BB84 has so far been established only against attacks on the polarization.

That analysis restricts Eve to the polarization degree of freedom. Here we show that the dephasing mechanism is itself a side channel. The dephasing is produced by entangling the polarization with the transverse position, and the position is carried by the same photon through the same channel. The rectilinear-basis bit is therefore also written onto the spatial mode, where Eve can read it without touching the polarization. We exploit this in three steps. First, we propose a simple attack on the spatial mode, a knife-edge entangling probe that records in a probe qubit on which side of the beam axis the photon travels. Second, we analyse the combined attack in which Eve uses this spatial probe together with the polarization probe of Ref.~\citenum{sabogal2025}. Third, we compare the attacks at a fixed QBER, which is the comparison that matters to Alice and Bob. For each attack we derive closed-form expressions for the QBER and for the R\'enyi information in the rectilinear and diagonal bases.

The spatial probe behaves as the mirror image of the polarization probe: it yields information in the rectilinear basis without any error in that basis, and causes errors only in the diagonal basis. Its information grows with $d$, whereas that of the polarization probe decreases. As a consequence, Eve's worst-case information at a fixed QBER has a minimum at a finite displacement, between $0.5$ and $0.6$ beam waists. At this optimum the scheme still performs clearly better than standard BB84, but the advantage is gradually reduced if the displacement is made larger. Our main conclusion is therefore that the decoherence-assisted protocol introduced in Ref.~\citenum{sabogal2025} remains more secure than standard BB84 also against the knife-edge spatial attack and against its combination with the polarization probe: the advantage is smaller than against the polarization probe alone, and it is largest for a displacement near the optimum, but within the attacks considered it does not disappear at any non-zero displacement. The underlying reason is the duality between which-path distinguishability and coherence~\cite{jaeger1995,englert1996}: the coherence that the dephasing removes from the polarization qubit reappears as path information in the channel.

The paper is organized as follows. Section~\ref{sec:bb84} reviews the BB84 protocol, the secret-key fraction, and the R\'enyi information and trace distance that we use to quantify Eve's knowledge. Section~\ref{sec:ep} summarises the entangling-probe attack on standard BB84 and its trade-off between information and disturbance. Section~\ref{sec:dec} reviews the decoherence-assisted scheme of Ref.~\citenum{sabogal2025} and its performance against the polarization entangling probe. Section~\ref{sec:spatial} presents the proposed knife-edge spatial probe, the resulting error rates and R\'enyi information in the rectilinear and diagonal bases, and an upper bound, in the form of a duality relation, that holds for any purely spatial attack. Section~\ref{sec:combined} treats the combined attack, in which Eve uses the spatial and polarization probes together. Section~\ref{sec:fixedQ} compares the attacks at fixed probe strengths and at a fixed QBER, determines the optimal displacement, and evaluates the secret fraction. Section~\ref{sec:conclusion} summarises the results, discusses countermeasures and limitations, and comments on the generality of the duality argument.

\section{The BB84 protocol}
\label{sec:bb84}

In this section we briefly review the BB84 protocol, which serves as the reference for the subsequent sections. The key is encoded in the polarization of single photons, and two measurement bases are used, the rectilinear basis $HV$ and the diagonal basis $DA$,
\begin{equation}
HV=\{\ket{H},\ket{V}\},
\qquad
DA=\{\ket{D},\ket{A}\}.
\label{eq:bases}
\end{equation}
The diagonal states are expressed in terms of the rectilinear states as
\begin{equation}
\ket{D}=\frac{\ket{H}+\ket{V}}{\sqrt{2}},
\qquad
\ket{A}=\frac{\ket{H}-\ket{V}}{\sqrt{2}}.
\label{eq:diag}
\end{equation}
The bit value $0$ is assigned to the states $\ket{H}$ and $\ket{D}$, and the bit value $1$ to $\ket{V}$ and $\ket{A}$.

\begin{figure}[H]
\centering
\includegraphics[width=0.6\textwidth]{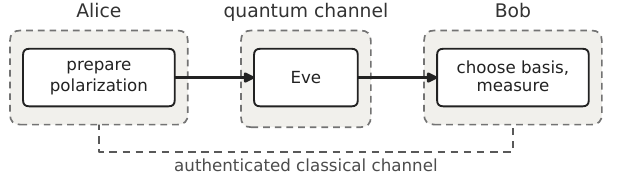}
\caption{Schematic of the BB84 protocol. Alice prepares the polarization state, Eve may act on the photon in the quantum channel, and Bob chooses a basis and measures. The dashed line is the authenticated classical channel used for sifting, parameter estimation, error correction and privacy amplification.}
\label{fig:bb84scheme}
\end{figure}

The protocol proceeds in the following steps, which are summarized in Fig.~\ref{fig:bb84scheme}. Preparation. For each photon, Alice chooses a bit value and one of the two bases at random and prepares the corresponding polarization state. Transmission. The photon is sent to Bob through a quantum channel. In the security analysis the channel is assumed to be entirely under Eve's control. Measurement. Bob chooses one of the two bases at random, measures the polarization in that basis, and records the outcome. Sifting. Over an authenticated public channel, Alice and Bob announce their bases, but not their bit values, and keep only the events in which the bases coincide. These events form the sifted key. Since both parties choose between two bases with equal probability, on average half of the detected photons contribute to the sifted key. Parameter estimation. Alice and Bob publicly compare the bit values of a random subset of the sifted key and use it to estimate the QBER. If the estimate exceeds a threshold fixed in advance, the protocol is aborted. Error correction. The remaining errors are removed with an error-correction code, which requires part of the key information to be disclosed over the public channel. Privacy amplification. Alice and Bob compress the corrected key into a shorter one with a universal hash function. The amount of compression is fixed by an upper bound on Eve's information, so that her knowledge of the final key becomes negligible.

In the asymptotic limit, the minimum amount of information disclosed in error correction is $h(\Q)$ bits per sifted bit, where $h(x)$ is the binary entropy function,
\begin{equation}
h(x)=-x\log_2x-(1-x)\log_2(1-x).
\label{eq:h}
\end{equation}

Within the framework of individual attacks, an important measure of Eve's knowledge is the second-order R\'enyi information $\IR$ about the error-free sifted bits~\cite{bennett1995,slutsky1998}. For a bit value $b$ and a measurement outcome $e$ obtained by Eve, it is defined as~\cite{slutsky1998}
\begin{equation}
\IR =
-\log_2\left[\sum_b P^2(b)\right]
+
\sum_e P(e)\,
\log_2\left[\sum_b P^2(b|e)\right],
\label{eq:renyi_def}
\end{equation}
where $P(b)$ is the probability of the bit value $b$, $P(e)$ the probability of the outcome $e$, and $P(b|e)$ the conditional probability of $b$ given $e$.

If Eve holds at most $\IR$ bits of R\'enyi information per sifted bit, the secret-key fraction that can be extracted per sifted bit in the asymptotic limit is~\cite{lutkenhaus2000}
\begin{equation}
r=1-f_{\rm EC}\,h(\Q)-\IR,
\label{eq:keyrate}
\end{equation}
where $f_{\rm EC}\geq 1$ is the inefficiency of the error-correction code, that is, the ratio between the information actually disclosed in error correction and the ideal value $h(\Q)$.

To guess the bit, Eve has to distinguish two quantum states of her probe, $\hat{\rho}_0$ and $\hat{\rho}_1$, which correspond to the bit values $0$ and $1$. The measurement that maximizes the probability of a correct guess is the minimum-error Helstrom measurement~\cite{helstrom1967}. For equal prior probabilities it succeeds with probability $P_{\rm correct}=(1+\D)/2$, where $\D$ is the trace distance between the two probe states,
\begin{equation}
\D=\frac{1}{2}
\left\|
\hat{\rho}_0-\hat{\rho}_1
\right\|_1,
\label{eq:trace_dist}
\end{equation}
and $\|\cdot\|_1$ denotes the trace norm. For all attacks considered in this work the two bit values enter symmetrically, so the Helstrom measurement identifies both of them with the same probability. The conditional probabilities of its two outcomes then take the form
\begin{equation}
P(b|e)=\frac{1\pm\D}{2},
\label{eq:Pbe}
\end{equation}
with the upper sign when the outcome agrees with the bit value. Inserting Eq.~\eqref{eq:Pbe} and the equal prior probabilities $P(b)=1/2$ into Eq.~\eqref{eq:renyi_def} gives the relation between the R\'enyi information and the trace distance~\cite{rastegin2016},
\begin{equation}
\IR=\log_2\left(1+\D^2\right).
\label{eq:renyi_D}
\end{equation}
Evaluating Eve's R\'enyi information therefore reduces to determining the trace distance between her two conditional probe states, and we use Eq.~\eqref{eq:renyi_D} throughout the rest of the paper.

\section{Entangling-probe attack on the BB84 protocol}
\label{sec:ep}

In this section we review the entangling-probe attack, a well-known eavesdropping strategy against BB84~\cite{fuchs1997,slutsky1998,brandt2005,shapiro2006}. Eve prepares a probe qubit $E_1$ in the initial state
\begin{equation}
\ket{T_{\rm in}}
=
\sqrt{1-S^2}\,\ket{+}+S\,\ket{-},
\label{eq:Tin}
\end{equation}
where $\{\ket{+},\ket{-}\}$ is an orthonormal basis of the probe and the parameter $0\leq S\leq 1$ sets the strength of the attack. She then couples the probe to Alice's photon through a C-NOT gate, with the photon polarization as the control qubit and the probe as the target qubit. When the control basis of the gate is rotated by $\pi/8$ with respect to the $HV$ basis, the gate acts in the same way on both BB84 bases~\cite{shapiro2006,sabogal2025}, and the input states are transformed as
\begin{equation}
\begin{aligned}
\ket{H}\ket{T_{\rm in}}
&\longrightarrow
\ket{H}\ket{T_+}+\ket{V}\ket{T_e},\\
\ket{V}\ket{T_{\rm in}}
&\longrightarrow
\ket{V}\ket{T_-}+\ket{H}\ket{T_e}.
\end{aligned}
\label{eq:cnot}
\end{equation}
Here $\ket{T_\pm}$ are the unnormalized probe states left behind when the polarization is unchanged,
\begin{equation}
\ket{T_\pm}
=
\sqrt{1-S^2}\,\ket{+}
\pm\frac{S}{\sqrt{2}}\ket{-},
\label{eq:Tpm}
\end{equation}
and $\ket{T_e}$ is the unnormalized probe state that accompanies a flip of the polarization,
\begin{equation}
\ket{T_e}
=
\frac{S}{\sqrt{2}}\ket{-}.
\label{eq:Te}
\end{equation}
The same relations hold with $H$ replaced by $D$ and $V$ by $A$.

After the interaction, Eve forwards the photon to Bob and stores her probe until Alice and Bob have announced their bases; she then measures the probe. The second term on the right-hand side of each line of Eq.~\eqref{eq:cnot} produces an error at Bob. Since the photon states of the two terms are orthogonal, the error probability is the squared norm of $\ket{T_e}$, and the QBER is
\begin{equation}
\Q
=
\braket{T_e}{T_e}
=
\frac{S^2}{2}.
\label{eq:qber_ep}
\end{equation}

When Bob obtains the correct bit, the probe is left in $\ket{T_+}$ or $\ket{T_-}$, depending on the bit value. These states have the squared norms
\begin{equation}
\braket{T_\pm}{T_\pm}
=
1-\frac{S^2}{2}
\label{eq:Tnorm}
\end{equation}
and the inner product
\begin{equation}
\braket{T_+}{T_-}
=
1-\frac{3S^2}{2}.
\label{eq:Tover}
\end{equation}
For two pure states $\ket{\psi}$ and $\ket{\phi}$, which need not be normalized, the trace distance of Eq.~\eqref{eq:trace_dist} between the corresponding normalized states is
\begin{equation}
\D(\psi,\phi)=\sqrt{1-\frac{|\braket{\psi}{\phi}|^2}{\braket{\psi}{\psi}\braket{\phi}{\phi}}}.
\label{eq:trace_pure}
\end{equation}
Applying Eq.~\eqref{eq:trace_pure} to $\ket{T_+}$ and $\ket{T_-}$ with Eqs.~\eqref{eq:Tnorm} and \eqref{eq:Tover}, we obtain the trace distance between Eve's two probe states,
\begin{equation}
\D_p
=
\sqrt{
1-
\left(
\frac{1-3S^2/2}{1-S^2/2}
\right)^2
}=
\frac{2\sqrt{2}\,S\sqrt{1-S^2}}{2-S^2}.
\label{eq:trace_ep}
\end{equation}

Inserting $\D=\D_p$ into the relation between R\'enyi information and trace distance, Eq.~\eqref{eq:renyi_D}, gives Eve's R\'enyi information as a function of the probe strength,
\begin{equation}
\IR=\log_2\!\left[1+\D_p^2\right]
=
\log_2\!\left[
1+
\frac{2S^2(1-S^2)}
{(1-S^2/2)^2}
\right].
\label{eq:bb84_S}
\end{equation}
To express this result through the quantity that Alice and Bob observe, we eliminate the probe strength with Eq.~\eqref{eq:qber_ep}, $S^2=2\,\Q$, and obtain
\begin{equation}
\IR
=
\log_2\!\left[
1+
\frac{4\,\Q\,(1-2\,\Q)}
{(1-\Q)^2}
\right].
\label{eq:bb84_ep}
\end{equation}
Because the rotated C-NOT gate acts identically on the two bases, Eqs.~\eqref{eq:qber_ep} and \eqref{eq:bb84_ep} hold for both of them: $\Q_{HV}=\Q_{DA}$ and $\IR^{HV}=\IR^{DA}$. No average over the bases is needed in standard BB84, and Eq.~\eqref{eq:bb84_ep} is also the information per sifted bit.

\begin{figure}[H]
\centering
\includegraphics[width=0.45\textwidth]{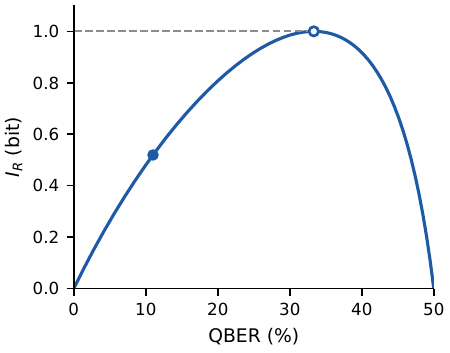}
\caption{R\'enyi information $\IR$ of Eve versus the QBER for the entangling-probe attack on standard BB84, Eq.~\eqref{eq:bb84_ep}. The filled dot marks $\Q=11\%$. The open circle marks the maximum, and the dashed line joins it to the value $\IR=1$ on the vertical axis.}
\label{fig:bb84IR}
\end{figure}

Equation~\eqref{eq:bb84_ep} is the well-known trade-off between Eve's information and the disturbance she causes, shown in Fig.~\ref{fig:bb84IR}. At the security threshold $\Q=11\%$, marked by the dot, Eve obtains $0.519$ bit of R\'enyi information per error-free sifted bit. The information increases with the QBER up to its maximum, $\IR=1$ bit, at $\Q=1/3$. At this point $S^2=2/3$, the overlap of Eq.~\eqref{eq:Tover} vanishes, and the two probe states are orthogonal, so that Eve identifies the bit with certainty. For a stronger interaction the overlap $1-3S^2/2$ becomes negative and grows in magnitude, so the two probe states become non-orthogonal again and $\IR$ decreases. At $S=1$, which corresponds to $\Q=1/2$, the initial probe state is $\ket{-}$ and Eqs.~\eqref{eq:Tpm} give $\ket{T_\pm}=\pm\ket{-}/\sqrt2$. The two probe states then differ only by a global sign, they describe the same physical state, and Eve's information vanishes. This regime lies far beyond any tolerable error rate, and an eavesdropper has no reason to use it.

\section{Decoherence-assisted BB84 under the entangling-probe attack}
\label{sec:dec}

\begin{figure}[H]
\centering
\includegraphics[width=0.85\textwidth]{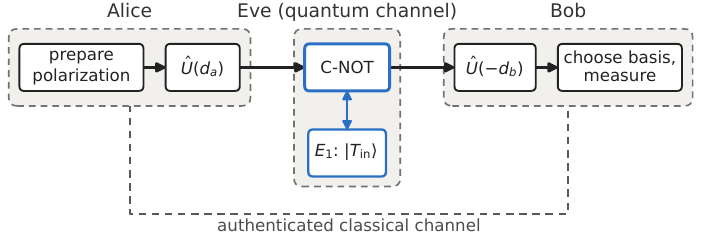}
\caption{Schematic of decoherence-assisted BB84 under the polarization entangling-probe attack. $\hat U(d_a)$ and $\hat U(-d_b)$ are the polarizing beam displacers of Alice and Bob. Eve couples the polarization to the probe qubit $E_1$, prepared in $\ket{T_{\rm in}}$, with a C-NOT gate. The dashed line is the authenticated classical channel.}
\label{fig:decscheme}
\end{figure}

In this section we review the decoherence-assisted QKD scheme proposed by Sabogal et al.~\cite{sabogal2025}, in which the transverse spatial mode of the photon serves as a controllable environment for its polarization, and its performance against the polarization entangling probe of Sec.~\ref{sec:ep}. Compared with BB84, the scheme adds a polarizing tunable beam displacer at Alice and another at Bob, a random choice of the displacement by each party, the announcement of the displacements during sifting, and a separate estimation of the QBER in each basis. The protocol runs as follows, and its sequence of operations together with the polarization entangling probe is shown in Fig.~\ref{fig:decscheme}. Preparation. Alice chooses a bit value and a basis at random, as in BB84, and in addition a displacement $d_a$ from a set agreed in advance. She prepares the polarization state and applies the beam displacer with displacement $d_a$. Transmission. The photon travels through the quantum channel, where Eve may act on it. Measurement. Bob chooses a basis and a displacement $d_b$ from the same set at random, applies the beam displacer with displacement $-d_b$, which undoes a displacement $d_b$, and measures the polarization with a polarizing beam splitter and bucket detectors that do not resolve the transverse position. Sifting. Alice and Bob announce their bases and their displacements, and keep only the events with equal bases and $d_a=d_b\equiv d$. Parameter estimation. Because the two bases are no longer equivalent, the QBER is estimated separately in the rectilinear and in the diagonal basis. Error correction and privacy amplification are carried out as in BB84.

To describe the displacers we consider one transverse coordinate $y$ of the photon and assume a Gaussian transverse mode of waist $w$. Its normalized amplitude is
\begin{equation}
f(y)=\left(\frac{2}{\pi w^2}\right)^{1/4} e^{-y^2/w^2}.
\label{eq:fy}
\end{equation}
We write $\ket{H,y}=\ket{H}\otimes\ket{y}$ for a photon with horizontal polarization at the transverse position $y$, and similarly for the other polarizations. The state prepared by Alice before her displacer is
\begin{equation}
\ket{\Psi}_A=\int\! dy\, f(y)\,\big(\alpha\ket{H,y}+\beta\ket{V,y}\big),
\label{eq:alice_state}
\end{equation}
where the complex amplitudes $\alpha$ and $\beta$, with $|\alpha|^2+|\beta|^2=1$, define the polarization state; for example, $\alpha=1$ and $\beta=0$ for $\ket{H}$, and $\alpha=\beta=1/\sqrt2$ for $\ket{D}$.

The polarizing tunable beam displacer~\cite{salazar2015,urrego2018} acts jointly on the polarization and the position. We denote by $\hat U(d)$ the unitary operator that shifts the horizontal component by $+d$ and the vertical component by $-d$ along $y$,
\begin{equation}
\hat U(d)\!\int\! dy\, f(y)\ket{H,y}=\!\int\! dy\, f(y-d)\ket{H,y},\qquad
\hat U(d)\!\int\! dy\, f(y)\ket{V,y}=\!\int\! dy\, f(y+d)\ket{V,y}.
\label{eq:U}
\end{equation}
The displacement $d$ is the parameter that the legitimate parties can tune. Alice applies $\hat U(d_a)$ after preparing the polarization, and Bob applies $\hat U(-d_b)$ before measuring it. Without Eve, the horizontal component then arrives at Bob centred at $y=d_a-d_b$ and the vertical component at $y=-(d_a-d_b)$. Since the bucket detectors do not resolve $y$, the position is traced out, and the polarization coherence $\alpha\beta^*$ is multiplied by the overlap of the two displaced modes,
\begin{equation}
\gamma_c=\int\!dy\,f\big(y-(d_a-d_b)\big)\,f\big(y+(d_a-d_b)\big)=\exp\!\left[-\frac{2(d_a-d_b)^2}{w^2}\right].
\label{eq:gammac}
\end{equation}
The rectilinear basis is not affected, whereas the diagonal basis shows the error rate $\tfrac12(1-\mathrm{Re}\,\gamma_c)$. Averaged over the two bases, which are used with equal probability, the error rate without Eve is therefore~\cite{sabogal2025}
\begin{equation}
\Q^{(0)}=\frac{1}{4}\big(1-\mathrm{Re}\,\gamma_c\big).
\label{eq:qber0}
\end{equation}
It vanishes when $d_a=d_b$, which is why the sifting step keeps only these events.

We now let Eve apply the C-NOT gate of Eq.~\eqref{eq:cnot} between the two displacers, in the channel where the horizontal and vertical components are centred at $y=+d$ and $y=-d$. The coherence available in the channel is set by the overlap of these two displaced modes,
\begin{equation}
\gz\equiv\int\!dy\,f(y-d)\,f(y+d)=e^{-2d^2/w^2}.
\label{eq:gamma0}
\end{equation}
A component whose polarization has been flipped by the probe is shifted by Bob's displacer in the wrong direction, and it ends up centred at $\pm2d$ instead of being recentred. For a rectilinear input, the photon is in a product state of polarization and position, and the result of Sec.~\ref{sec:ep} holds unchanged. For a diagonal input, we project the final state onto the polarization that Bob should find and trace over the position, using the overlaps $\int\!dy\,f(y)f(y\pm2d)=\gz$ and $\int\!dy\,f(y+2d)f(y-2d)=\gz^4$. Conditioned on a correct detection by Bob, Eve's probe is left in the unnormalized state
\begin{equation}
\hat\rho^{(E_1)}_{D,A}=(1-S^2)\ketbra{+}{+}+\frac{S^2(1+\gz^4)}{4}\ketbra{-}{-}\pm\frac{S\sqrt{1-S^2}}{\sqrt2}\,\gz\,\big(\ketbra{+}{-}+\ketbra{-}{+}\big),
\label{eq:rhoDA_pol}
\end{equation}
where the upper sign refers to the input $\ket{D}$ and the lower sign to $\ket{A}$. The trace of each operator is the probability $1-\Q_{DA}$ of a correct detection, and the difference of the two operators is proportional to $\gz$.

The QBER and the R\'enyi information in the rectilinear and diagonal bases are obtained as follows~\cite{sabogal2025}. In the rectilinear basis the error rate is that of standard BB84, Eq.~\eqref{eq:qber_ep},
\begin{equation}
\Q_{HV} = \frac{S^2}{2},
\label{eq:qhv_pol}
\end{equation}
and in the diagonal basis it is one minus the trace of the operator in Eq.~\eqref{eq:rhoDA_pol},
\begin{equation}
\Q_{DA} = \frac{(3-\gz^4)\,S^2}{4}.
\label{eq:qda_pol}
\end{equation}
The R\'enyi information in the rectilinear basis is that of Eq.~\eqref{eq:bb84_S},
\begin{equation}
\IR^{HV} = \log_2\!\left[1+\frac{2S^2(1-S^2)}{(1-S^2/2)^2}\right].
\label{eq:ihv_pol}
\end{equation}
In the diagonal basis the trace distance between the two normalized probe states is $\D^{DA}=\sqrt2\,S\sqrt{1-S^2}\,\gz/(1-\Q_{DA})$, and Eq.~\eqref{eq:renyi_D} gives
\begin{equation}
\IR^{DA} = \log_2\!\left[1+\frac{32\,S^2(1-S^2)\,\gz^2}{\big(4+S^2(\gz^4-3)\big)^2}\right].
\label{eq:ida_pol}
\end{equation}
The rectilinear-basis results do not depend on $d$, while the diagonal-basis information is suppressed by the factor $\gz^2$ and vanishes for $d\gg w$. At the same time the diagonal-basis error rate grows only moderately, from $S^2/2$ at $d=0$ to $3S^2/4$ for $d\gg w$, so that $1\le\Q_{DA}/\Q_{HV}\le3/2$.

Since the two bases are used with equal probability, the total quantities per sifted bit are obtained as follows. The total R\'enyi information is the average of the values in the two bases,
\begin{equation}
\IR=\frac{1}{2}\big(\IR^{HV}+\IR^{DA}\big),
\label{eq:IRtot}
\end{equation}
and the total QBER observed by Alice and Bob is the mean of the two error rates,
\begin{equation}
\Q=\frac{1}{2}\big(\Q_{HV}+\Q_{DA}\big).
\label{eq:Qtot}
\end{equation}

\begin{figure}[H]
\centering
\panl{fig:pol:a}{a}\panl{fig:pol:b}{b}%
\panel[0.45]{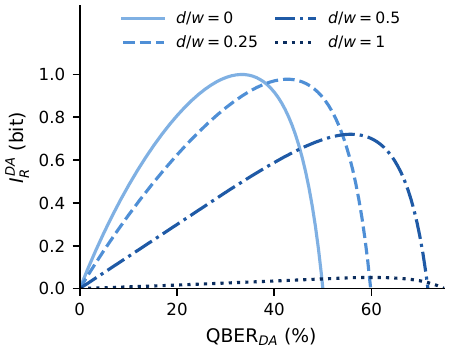}\hspace{0.05\textwidth}%
\panel[0.45]{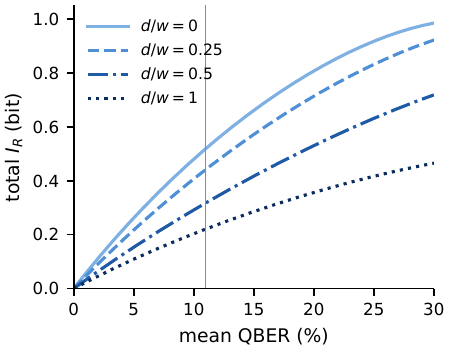}
\caption{Polarization entangling-probe attack on decoherence-assisted BB84 for $d/w=0$ (solid), $0.25$ (dashed), $0.5$ (dash-dotted) and $1$ (dotted). (a) Diagonal-basis R\'enyi information, Eq.~\eqref{eq:ida_pol}, versus diagonal-basis QBER, Eq.~\eqref{eq:qda_pol}. (b) Total R\'enyi information, Eq.~\eqref{eq:IRtot}, versus mean QBER, Eq.~\eqref{eq:Qtot}; the thin vertical line marks $\Q=11\%$. Each curve is obtained by varying $S$ from $0$ to $1$.}
\label{fig:pol}
\end{figure}

Figure~\ref{fig:pol} shows these results for several displacements. Figure~\ref{fig:pol:a} shows the diagonal-basis information against the diagonal-basis error rate, each curve being traced by varying $S$ from $0$ to $1$. For $d=0$ the curve coincides with that of standard BB84 in Fig.~\ref{fig:bb84IR}. As $d$ increases, the curves are lowered by the factor $\gz^2$ and extend to larger error rates, since the maximum diagonal-basis error rate $(3-\gz^4)/4$ grows from $1/2$ towards $3/4$; for $d=w$ the diagonal basis leaks almost no information. Figure~\ref{fig:pol:b} shows the total information of Eq.~\eqref{eq:IRtot} against the mean QBER of Eq.~\eqref{eq:Qtot}. At a fixed QBER the information decreases monotonically with $d$. At $\Q=11\%$ it drops from $0.519$ bit for $d=0$ to $0.216$ bit for $d\gg w$, where only the rectilinear basis still leaks information. This is the security improvement reported in Ref.~\citenum{sabogal2025}.

\section{Spatial knife-edge entangling-probe attack}
\label{sec:spatial}

The scheme of Sabogal et al. has, besides the polarization, a spatial part. Between the two displacers the polarization of the photon is entangled with its transverse position, and this position travels through the same channel that is accessible to Eve. The spatial part can therefore be attacked as well. In this section we propose such an attack, a knife-edge entangling probe that interacts only with the transverse position of the photon, and we analyse its effect on the protocol.

In the proposed attack, Eve places a knife edge on the beam axis, $y=0$, and uses it to correlate a second probe qubit $E_2$ with the half-plane, above or below the axis, in which the photon travels. The interaction does not touch the polarization. One can picture it as a D-shaped mirror that separates the two halves of the beam, followed by a controlled interaction with the probe on one of them and a recombination of the two halves. This interaction is idealized to the same degree as the C-NOT gate of the polarization probe, which also requires a non-destructive interaction with a single photon~\cite{shapiro2006}. Because the edge sits on the beam axis, Eve does not need to know $d$ at the time of the interaction. As in the polarization attack, she stores her probe and measures it once the bases and the displacements have been announced.

\begin{figure}[H]
\centering
\includegraphics[width=0.85\textwidth]{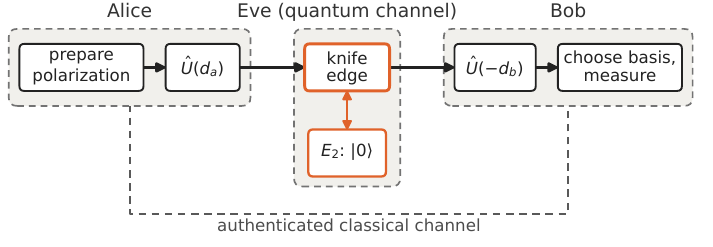}
\caption{Schematic of decoherence-assisted BB84 under the proposed knife-edge attack. Eve couples the transverse half-plane of the photon to the probe qubit $E_2$, prepared in $\ket{0}$, with a knife-edge interaction. Other elements as in Fig.~\ref{fig:decscheme}.}
\label{fig:spscheme}
\end{figure}

Under this attack the protocol of Sec.~\ref{sec:dec} proceeds as follows. Preparation. Alice chooses a bit value, a basis and a displacement $d_a$ at random, prepares the polarization state and applies $\hat U(d_a)$. For the events that survive sifting $d_a=d$, and between the two displacers the photon is in the state
\begin{equation}
\ket{\Psi}_{\rm ch}=\alpha\ket{H}\ket{f_{+d}}+\beta\ket{V}\ket{f_{-d}},
\label{eq:channel_state}
\end{equation}
where $\ket{f_{\pm d}}\equiv\int\!dy\,f(y\mp d)\ket{y}$ are the transverse modes centred at $y=\pm d$. Their overlap is $\braket{f_{+d}}{f_{-d}}=\gz$, Eq.~\eqref{eq:gamma0}. Transmission and attack. In the channel, Eve prepares $E_2$ in the state $\ket{0}$ and applies the unitary operator
\begin{equation}
\Usp=\exp\!\left[-i\,\frac{\varphi}{2}\,\sgn(\hat y)\otimes\hat\sigma_y^{(E_2)}\right],
\label{eq:Usp}
\end{equation}
where $\sgn(\hat y)$ is the sign of the transverse position operator and $\hat\sigma_y^{(E_2)}$ is the Pauli operator $\hat\sigma_y$ acting on $E_2$. The operator $\Usp$ labels each transverse position with one of two probe states,
\begin{equation}
\ket{y}\ket{0}\;\longrightarrow\;\ket{y}\ket{e_{\sgn y}},
\label{eq:label}
\end{equation}
which are
\begin{equation}
\ket{e_\pm}=\cos\frac{\varphi}{2}\ket{0}\pm\sin\frac{\varphi}{2}\ket{1}.
\label{eq:epm}
\end{equation}
The parameter $\varphi\in[0,\pi/2]$ sets the strength of the attack through the overlap $\braket{e_+}{e_-}=\cos\varphi$. For $\varphi=0$ nothing happens, and $\varphi=\pi/2$ is a projective, non-destructive measurement of the half-plane. Eve keeps $E_2$ in a quantum memory. Measurement. Bob chooses a basis and a displacement $d_b$ at random, applies $\hat U(-d_b)$ and measures the polarization with bucket detectors. For the events with $d_b=d$, his displacer recentres both polarization components. The labels, however, were attached in the coordinates of the channel. In Bob's coordinates the edge therefore lies at $y=-d$ for the horizontal component and at $y=+d$ for the vertical component. Sifting. Bases and displacements are announced, and the events with equal bases and $d_a=d_b=d$ are kept. Eve's measurement. Knowing the basis and the displacement of each kept event, Eve performs the minimum-error measurement on $E_2$. Parameter estimation. Alice and Bob estimate $\Q_{HV}$ and $\Q_{DA}$ separately and abort if either exceeds its tolerated value. Error correction and privacy amplification are carried out as in BB84, with the key shortened according to Eq.~\eqref{eq:keyrate}. This sequence of operations is shown in Fig.~\ref{fig:spscheme}.

\begin{figure}[H]
\centering
\panel[0.45]{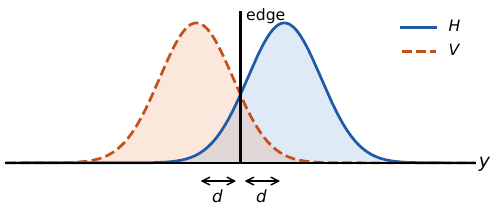}\hspace{0.05\textwidth}%
\panel[0.45]{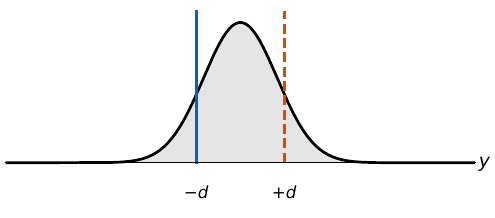}
\caption{Transverse intensity profiles under the knife-edge attack. (a) In the channel: horizontal component $H$ (solid) centred at $y=+d$, vertical component $V$ (dashed) centred at $y=-d$, and knife edge on the beam axis (vertical line). (b) After Bob's displacer: common recentred profile, with the position of the edge for the horizontal component (solid vertical line, $y=-d$) and for the vertical component (dashed vertical line, $y=+d$).}
\label{fig:profiles}
\end{figure}

The transverse profiles relevant to the attack are shown in Fig.~\ref{fig:profiles}. In the channel, Fig.~\ref{fig:profiles}(a), the horizontal component travels around $y=+d$ and the vertical component around $y=-d$, so that the state of Eq.~\eqref{eq:channel_state} carries the rectilinear-basis bit in the transverse position. Eve can read it there without interacting with the polarization at all. The coherence $\gz$, which hides the diagonal basis from the polarization probe, and the distinguishability of the two paths are two aspects of the same entanglement. After Bob's displacer, Fig.~\ref{fig:profiles}(b), both components are recentred, and the edge appears at $y=-d$ for the horizontal component and at $y=+d$ for the vertical one. The labels of the two components therefore coincide outside the strip $|y|<d$ and differ inside it. The probability carried by this strip is
\begin{equation}
\eo\equiv\int_{-d}^{d}|f(y)|^2\,dy=\erf\!\left(\frac{\sqrt2\,d}{w}\right),
\label{eq:eps1}
\end{equation}
where $\erf$ is the error function.

We first consider the rectilinear basis. If Alice sends $\ket{H}$, the spatial mode in the channel is $f(y-d)$. Eve's interaction labels the photon with $\ket{e_+}$ for $y>0$ and with $\ket{e_-}$ for $y<0$, and Bob's displacer moves the edge to $y=-d$. The state that reaches Bob's detectors is
\begin{equation}
\ket{\Psi_H}=\ket{H}\int\!dy\,f(y)\ket{y}\,\Big[\Theta(y+d)\ket{e_+}+\Theta(-y-d)\ket{e_-}\Big],
\label{eq:psiH_sp}
\end{equation}
where $\Theta$ is the Heaviside step function. The polarization is unchanged, so Bob always finds $H$. Tracing over the position, which the bucket detectors do not resolve, leaves the probe in the state
\begin{equation}
\hat\rho^{(E_2)}_H=p\,\ketbra{e_+}{e_+}+(1-p)\,\ketbra{e_-}{e_-},
\label{eq:rhoH_sp}
\end{equation}
where $p$ is the probability that a photon of the horizontal beam, centred at $+d$ in the channel, is found in the upper half-plane,
\begin{equation}
p=\int_{-d}^{\infty}|f(y)|^2\,dy=\frac{1+\eo}{2}.
\label{eq:p}
\end{equation}
For the input $\ket{V}$ the roles of $p$ and $1-p$ are exchanged, hence $\hat\rho^{(E_2)}_H-\hat\rho^{(E_2)}_V=\eo\,(\ketbra{e_+}{e_+}-\ketbra{e_-}{e_-})$. Since the trace distance between the pure states $\ket{e_+}$ and $\ket{e_-}$ is $\sin\varphi$ by Eq.~\eqref{eq:trace_pure}, the trace distance between Eve's two probe states is
\begin{equation}
\D_s^{HV}=\eo\sin\varphi .
\label{eq:Ds}
\end{equation}
For the spatial attack alone, the QBER and the R\'enyi information in the rectilinear basis are therefore obtained as follows. No error is produced,
\begin{equation}
\Q_{HV}=0,
\label{eq:sp_qhv}
\end{equation}
and Eq.~\eqref{eq:renyi_D} with Eq.~\eqref{eq:Ds} gives
\begin{equation}
\IR^{HV}=\log_2\!\big(1+\eo^2\sin^2\varphi\big).
\label{eq:sp_hv}
\end{equation}
Eve thus gains information about the rectilinear basis without producing a single error in it. For $d\gg w$ and $\varphi=\pi/2$ she learns the rectilinear bit with certainty.

We now turn to the diagonal basis. For the input $\ket{D}$ both polarization components are present. After Bob's displacer both are recentred, but, as Fig.~\ref{fig:profiles}(b) shows, they carry different labels. The state that reaches Bob's detectors is
\begin{equation}
\ket{\Psi_D}=\frac{1}{\sqrt2}\int\!dy\,f(y)\ket{y}\Big[\ket{H}\ket{a(y)}+\ket{V}\ket{b(y)}\Big],
\label{eq:psiD_sp}
\end{equation}
where $\ket{a(y)}=\ket{e_{\sgn(y+d)}}$ is the label of the horizontal component and $\ket{b(y)}=\ket{e_{\sgn(y-d)}}$ that of the vertical component. The two labels differ only inside the strip $|y|<d$, where $\ket{a}=\ket{e_+}$ and $\ket{b}=\ket{e_-}$. A photon detected there has revealed its path, and hence its rectilinear polarization, to Eve, and this destroys the coherence between $H$ and $V$. Projecting Eq.~\eqref{eq:psiD_sp} onto $\ket{D}$ and $\ket{A}$ gives the probe vectors $\tfrac12 f(y)\big(\ket{a(y)}\pm\ket{b(y)}\big)$. The error probability is the weight of the $\ket{A}$ component. Since the strip carries the probability $\eo$ of Eq.~\eqref{eq:eps1}, the QBER in the diagonal basis is obtained as follows:
\begin{equation}
\Q_{DA}=\int\!dy\,\frac{|f(y)|^2}{4}\,\big\|\ket{a(y)}-\ket{b(y)}\big\|^2
=\frac{\eo}{4}\,\big\|\ket{e_+}-\ket{e_-}\big\|^2=\eo\,\sin^2\frac{\varphi}{2}.
\label{eq:sp_qber}
\end{equation}
Conditioned on a correct detection, the probe state follows from $\tfrac12f(y)\big(\ket{a(y)}+\ket{b(y)}\big)$. Outside the strip this vector is $f(y)\ket{e_\pm}$, with weight $(1-\eo)/2$ on each side, and inside the strip it is $f(y)\cos(\varphi/2)\ket{0}$. For the input $\ket{A}$ only the sign of the vertical term changes, and this sign is compensated by the projection onto $\ket{A}$. The unnormalized probe states for the two diagonal inputs are therefore equal,
\begin{equation}
\hat\rho^{(E_2)}_D=\hat\rho^{(E_2)}_A=\frac{1-\eo}{2}\Big(\ketbra{e_+}{e_+}+\ketbra{e_-}{e_-}\Big)+\eo\cos^2\!\frac{\varphi}{2}\,\ketbra{0}{0},
\label{eq:sp_da}
\end{equation}
so that the trace distance $\D_s^{DA}$ and the diagonal-basis information both vanish,
\begin{equation}
\IR^{DA}=0 .
\label{eq:sp_ida}
\end{equation}

With Eqs.~\eqref{eq:IRtot} and \eqref{eq:Qtot}, the total quantities per sifted bit for the spatial attack are obtained as follows. The mean QBER is
\begin{equation}
\Q=\frac{\eo}{2}\sin^2\frac{\varphi}{2},
\label{eq:sp_qtot}
\end{equation}
and the total R\'enyi information is
\begin{equation}
\IR=\frac12\log_2\!\big(1+\eo^2\sin^2\varphi\big).
\label{eq:sp_itot}
\end{equation}

\begin{figure}[H]
\centering
\panel[0.45]{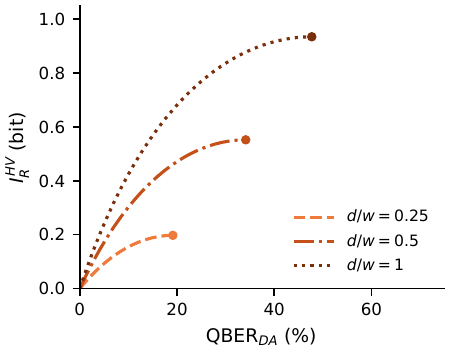}\hspace{0.05\textwidth}%
\panel[0.45]{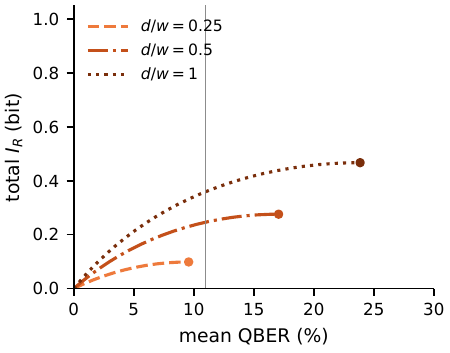}
\caption{Knife-edge attack on decoherence-assisted BB84 for $d/w=0.25$ (dashed), $0.5$ (dash-dotted) and $1$ (dotted). (a) Rectilinear-basis R\'enyi information, Eq.~\eqref{eq:sp_hv}, versus diagonal-basis QBER, Eq.~\eqref{eq:sp_qber}; the rectilinear-basis QBER is zero. (b) Total R\'enyi information, Eq.~\eqref{eq:sp_itot}, versus mean QBER, Eq.~\eqref{eq:sp_qtot}; the thin vertical line marks $\Q=11\%$. Each curve is obtained by varying $\varphi$ from $0$ to $\pi/2$, and the dot marks $\varphi=\pi/2$.}
\label{fig:sp}
\end{figure}

The spatial probe is the mirror image of the polarization probe. The polarization probe becomes blind in the diagonal basis for large $d$ and causes errors in both bases, with $1\le\Q_{DA}/\Q_{HV}\le 3/2$. The spatial probe is blind in the diagonal basis for any $d$, obtains its information from the rectilinear basis without errors, and causes errors only in the diagonal basis. Figure~\ref{fig:sp} shows the corresponding curves, in the same form as Fig.~\ref{fig:pol} for the polarization attack. For $d=0$ the two beams coincide, $\eo=0$, and the spatial probe has no effect, so this case is not shown. Panel (a) shows the rectilinear-basis information against the diagonal-basis error rate, which are the two quantities that the spatial probe affects. In contrast with Fig.~\ref{fig:pol}(a), the curves rise with increasing $d$, because the two paths become more distinguishable. Each curve ends at $\varphi=\pi/2$, where $\Q_{DA}=\eo/2$ and $\IR^{HV}=\log_2(1+\eo^2)$. Panel (b) shows the total information against the mean QBER. At a fixed QBER, Eve's information now increases with $d$, which is the opposite of the behaviour in Fig.~\ref{fig:pol}(b). The largest mean QBER that the spatial probe can produce is $\eo/4$, so for small displacements it can reach only small error rates. In the limit $d\gg w$ and $\varphi=\pi/2$, Eve obtains $1/2$ bit per sifted bit at a mean QBER of $25\%$.

\subsection{Upper bound and duality relation}
\label{sub:bound}

The knife edge is one particular spatial attack. A bound valid for any attack that acts on the spatial mode alone follows from the fact that, by Eq.~\eqref{eq:channel_state}, the rectilinear bit is encoded in the two pure states $\ket{f_{\pm d}}$. By Eq.~\eqref{eq:trace_pure}, their trace distance is $\sqrt{1-\gz^2}$. No physical operation can increase the trace distance between two states~\cite{nielsen2010}, and so the trace distance $\D_s^{HV}$ between the probe states that any purely spatial attack produces is bounded by
\begin{equation}
\D_s^{HV}\le\sqrt{1-\gz^2}.
\label{eq:bound}
\end{equation}
Squaring both sides, we can write this bound as
\begin{equation}
\big(\D_s^{HV}\big)^2+\gz^2\le 1 .
\label{eq:duality}
\end{equation}
Equation~\eqref{eq:duality} has the form of the duality relation between path distinguishability and fringe visibility~\cite{jaeger1995,englert1996}, with $\gz$ in the role of the visibility. Any reduction of $\gz$, which is what suppresses the diagonal-basis information of the polarization probe in Eq.~\eqref{eq:ida_pol}, makes the same amount of which-path information available in the channel.

\begin{figure}[H]
\centering
\panel[0.45]{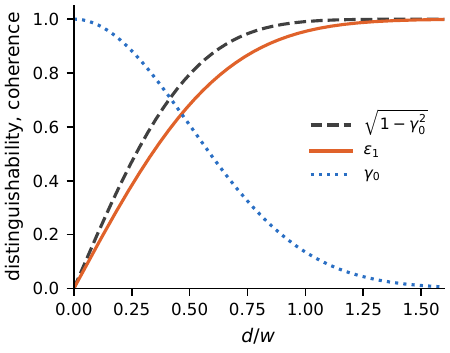}\hspace{0.05\textwidth}%
\panel[0.45]{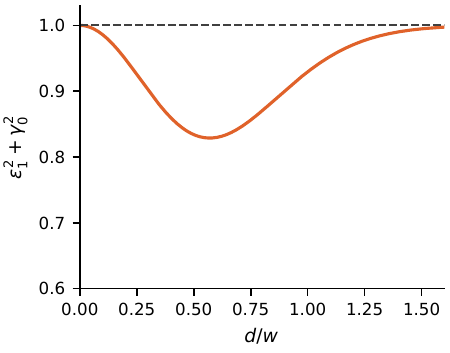}
\caption{Knife-edge attack compared with the bound for spatial attacks, versus $d/w$. (a) Rectilinear-basis trace distance reached by the knife-edge probe with $\varphi=\pi/2$, $\eo$ (solid), upper bound $\sqrt{1-\gz^2}$ of Eq.~\eqref{eq:bound} (dashed), and coherence $\gz$ (dotted). (b) Left-hand side of Eq.~\eqref{eq:duality} for the knife-edge probe with $\varphi=\pi/2$ (solid); the dashed line marks the limit $1$.}
\label{fig:bound}
\end{figure}

Figure~\ref{fig:bound} compares the knife-edge probe with this bound. For $\varphi=\pi/2$ the knife-edge probe reaches $\D_s^{HV}=\eo$. As panel (a) shows, $\eo$ grows with $d$ while $\gz$ decays, and $\eo$ stays below the bound of Eq.~\eqref{eq:bound}. For $d\ll w$ the knife-edge probe reaches a fraction $\sqrt{2/\pi}\approx0.80$ of the bound, and for $d\gtrsim w$ it essentially saturates the bound. Panel (b) shows the left-hand side of Eq.~\eqref{eq:duality} for the knife-edge probe. It equals $1$ at $d=0$ and for $d\gg w$, and drops to a minimum of about $0.83$ near $d\approx0.57\,w$, where the knife edge is least efficient compared with an optimal spatial measurement.

\section{Combined polarization and spatial attack}
\label{sec:combined}

We now consider an attack that combines the polarization and spatial attacks: Eve applies both probes to the same photon. In this section we derive the QBER and the R\'enyi information in the rectilinear and diagonal bases for this combined attack, and we determine the largest total information that Eve can obtain at a given mean QBER.

\begin{figure}[H]
\centering
\includegraphics[width=0.85\textwidth]{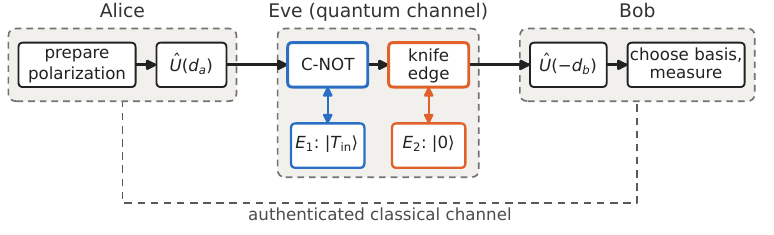}
\caption{Schematic of decoherence-assisted BB84 under the combined attack. Eve applies the C-NOT gate with probe $E_1$ and the knife-edge interaction with probe $E_2$ to the same photon. Other elements as in Fig.~\ref{fig:decscheme}.}
\label{fig:combscheme}
\end{figure}

Eve couples the probe $E_1$ to the polarization with the C-NOT gate of Eq.~\eqref{eq:cnot}, with strength $S$, and the probe $E_2$ to the transverse half-plane with the knife-edge interaction of Eq.~\eqref{eq:Usp}, with strength $\varphi$. The sequence of operations is shown in Fig.~\ref{fig:combscheme}. The two interactions act on different degrees of freedom of the photon and commute, so their order is irrelevant. The protocol is the one described in Sec.~\ref{sec:spatial}, except that in step 2 Eve applies both interactions and in step 5 she performs the minimum-error measurement on the joint four-dimensional state of $E_1$ and $E_2$.

With the probe states of Eqs.~\eqref{eq:Tpm} and \eqref{eq:Te} and the labels $\ket{a(y)}$ and $\ket{b(y)}$ defined after Eq.~\eqref{eq:psiD_sp}, the state that reaches Bob's detectors for the input $\ket{D}$ is
\begin{align}
\ket{\Psi_D}=\frac{1}{\sqrt2}\int\!dy\,\ket{y}\Big\{&\ket{H}\big[f(y)\ket{T_+}+f(y+2d)\ket{T_e}\big]\ket{a(y)}
+\ket{V}\big[f(y)\ket{T_-}+f(y-2d)\ket{T_e}\big]\ket{b(y)}\Big\}.
\label{eq:psiD_comb}
\end{align}
The terms with $f(y\pm2d)$ are the polarization-flipped components that Bob's displacer has shifted in the wrong direction. For the input $\ket{A}$ the second line changes sign. For the input $\ket{H}$ the corresponding state is
\begin{equation}
\ket{\Psi_H}=\int\!dy\,\ket{y}\Big[\ket{H}f(y)\ket{T_+}\ket{a(y)}+\ket{V}f(y-2d)\ket{T_e}\ket{b(y)}\Big],
\label{eq:psiH_comb}
\end{equation}
and the state for $\ket{V}$ follows analogously.

The error rates are obtained as follows. In the rectilinear basis the spatial probe adds no error, and the QBER is that of the polarization probe, Eq.~\eqref{eq:qhv_pol},
\begin{equation}
\Q_{HV}=\frac{S^2}{2}.
\label{eq:comb_qhv}
\end{equation}
In the diagonal basis, the error probability is the squared norm of the projection of Eq.~\eqref{eq:psiD_comb} onto $\ket{A}$. The cross terms between the two lines cancel under the symmetry $y\to-y$, and the remaining terms are evaluated with the Gaussian identity
\begin{equation}
f(y+2d)f(y-2d)=\gz^4|f(y)|^2.
\end{equation}
The result is
\begin{equation}
\Q_{DA}=Q_p+Q_s-2\,Q_pQ_s,
\label{eq:comb_qber}
\end{equation}
where
\begin{equation}
Q_p=\frac{(3-\gz^4)\,S^2}{4},\qquad Q_s=\eo\sin^2\frac{\varphi}{2},
\end{equation}
are the diagonal-basis error rates of the polarization probe alone, Eq.~\eqref{eq:qda_pol}, and of the spatial probe alone, Eq.~\eqref{eq:sp_qber}, respectively. Equation~\eqref{eq:comb_qber} is the composition rule of two independent binary symmetric channels with flip probabilities $Q_p$ and $Q_s$: an error occurs when exactly one of the two attacks flips the bit.

The R\'enyi information in the rectilinear basis is obtained as follows. When Bob detects the rectilinear bit correctly, Eve's joint state is a product,
\begin{equation}
\hat\rho_H=\hat\tau_+\otimes\hat\sigma_H,\qquad
\hat\rho_V=\hat\tau_-\otimes\hat\sigma_V.
\end{equation}
Here $\hat\tau_\pm$ are the projectors on the normalized states $\ket{T_\pm}$, and $\hat\sigma_{H,V}$ are the normalized states of $E_2$ given by Eq.~\eqref{eq:rhoH_sp} and its counterpart for $\ket{V}$. We write each factor with the identity $\Id$ and the vector $\hat{\bm\sigma}$ of Pauli operators,
\begin{equation}
\hat\tau_\pm=\tfrac12\big(\Id+\bm n_\pm\cdot\hat{\bm\sigma}\big),\qquad
\hat\sigma_{H,V}=\tfrac12\big(\Id+\bm m_{H,V}\cdot\hat{\bm\sigma}\big),
\end{equation}
where $\bm n_\pm$ are unit vectors with $|\bm n_+-\bm n_-|=2\D_p$ and
\begin{equation}
\bm m_{H,V}=(\pm\eo\sin\varphi,0,\cos\varphi).
\end{equation}
The operator $\hat\rho_H-\hat\rho_V$ then has the eigenvalues $\pm(u+v)$ and $\pm(u-v)$, with
\begin{equation}
u=\tfrac12\big(\D_p^2+\D_s^2-\D_p^2\D_s^2\big)^{1/2},\qquad
v=\tfrac12\big(\D_p^2\cos^2\varphi+\D_s^2\big)^{1/2}\le u,
\end{equation}
where $\D_p$ is given by Eq.~\eqref{eq:trace_ep} and $\D_s=\eo\sin\varphi$ by Eq.~\eqref{eq:Ds}. The trace distance is therefore $2u$, or
\begin{equation}
\big(\D^{HV}\big)^2=\D_p^2+\D_s^2-\D_p^2\D_s^2,
\label{eq:comb_dhv}
\end{equation}
and Eq.~\eqref{eq:renyi_D} gives
\begin{equation}
\IR^{HV}=\log_2\!\big(1+\D_p^2+\D_s^2-\D_p^2\D_s^2\big).
\label{eq:comb_hv}
\end{equation}
Equation~\eqref{eq:comb_dhv} can also be written as $1-(\D^{HV})^2=(1-\D_p^2)(1-\D_s^2)$. The two probes thus contribute as independent sources of evidence, and the joint information is larger than that of either probe alone and smaller than the sum of the two.

The R\'enyi information in the diagonal basis is obtained from the difference of Eve's unnormalized states conditioned on a correct detection. Projecting Eq.~\eqref{eq:psiD_comb} and its counterpart for $\ket{A}$ onto the correct polarization and tracing over the position, we find the Hermitian operator on $E_1\otimes E_2$
\begin{equation}
\hat\Delta=\hat\rho_D-\hat\rho_A=\frac12\Big[\ketbra{T_+}{T_e}\otimes\hat K_1+\ketbra{T_-}{T_e}\otimes\hat K_2\Big]+{\rm h.c.},
\label{eq:Delta}
\end{equation}
where h.c. denotes the Hermitian conjugate. The operators $\hat K_1$ and $\hat K_2$ act on $E_2$ and are
\begin{equation}
\hat K_1=\gz\left[\hat E_++\left(1-\frac{\et}{2}\right)\hat E_-+\frac{\et}{2}\hat C\right]
\label{eq:K1}
\end{equation}
and
\begin{equation}
\hat K_2=\gz\left[\left(1-\frac{\et}{2}\right)\hat E_++\hat E_-+\frac{\et}{2}\hat C^\dagger\right],
\label{eq:K2}
\end{equation}
with $\hat E_\pm=\ketbra{e_\pm}{e_\pm}$, $\hat C=\ketbra{e_+}{e_-}$ and $\et=\erf(2\sqrt2\,d/w)$, the probability that a mode centred at $y=0$ lies within $|y|<2d$. The trace distance between the normalized probe states is
\begin{equation}
\D^{DA}=\frac{\|\hat\Delta\|_1}{2\,(1-\Q_{DA})},
\label{eq:comb_dda}
\end{equation}
where the trace norm $\|\hat\Delta\|_1$ is the sum of the absolute values of the four eigenvalues of $\hat\Delta$. Equation~\eqref{eq:renyi_D} then gives
\begin{equation}
\IR^{DA}=\log_2\!\big[1+(\D^{DA})^2\big].
\label{eq:comb_da}
\end{equation}
For $\varphi=0$ one has $\hat K_1=\hat K_2=2\gz\ketbra{0}{0}$, and Eq.~\eqref{eq:ida_pol} is recovered. On its own the spatial probe gives no information in the diagonal basis. In the presence of the polarization probe it adds a small amount, because the label on $E_2$ is correlated with the position of the wrongly displaced component that accompanies $\ket{T_e}$.

\begin{figure}[H]
\centering
\includegraphics[width=0.5\textwidth]{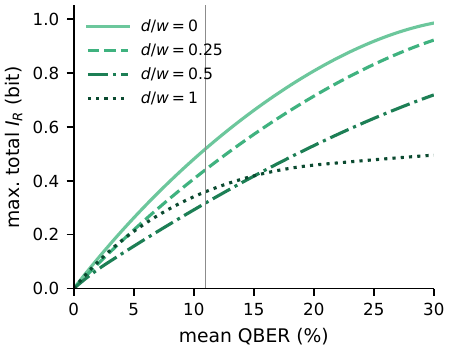}
\caption{Combined attack on decoherence-assisted BB84: maximum total R\'enyi information, Eq.~\eqref{eq:IRtot}, over all pairs $(S,\varphi)$ that produce a given mean QBER, versus the mean QBER, Eq.~\eqref{eq:Qtot}, for $d/w=0$ (solid), $0.25$ (dashed), $0.5$ (dash-dotted) and $1$ (dotted). The thin vertical line marks $\Q=11\%$.}
\label{fig:comb}
\end{figure}

In the combined attack Eve has two parameters, $S$ and $\varphi$, and different pairs can produce the same mean QBER of Eq.~\eqref{eq:Qtot}. For each mean QBER we therefore take the largest total R\'enyi information, Eq.~\eqref{eq:IRtot}, over all pairs $(S,\varphi)$ that produce it. For a given $\varphi$, the constraint fixes $S$ through Eqs.~\eqref{eq:comb_qhv} and \eqref{eq:comb_qber}, and the maximum is then taken over $\varphi$. The result is shown in Fig.~\ref{fig:comb}, which is the counterpart of Figs.~\ref{fig:pol}(b) and \ref{fig:sp}(b). For $d=0$ the spatial probe has no effect, and the curve coincides with that of standard BB84. With increasing displacement the polarization part of the attack becomes weaker while the spatial part becomes stronger, so that the curves no longer decrease monotonically with $d$. For example, at $\Q=11\%$ the maximum information is $0.519$, $0.442$, $0.318$ and $0.360$ bit for $d/w=0$, $0.25$, $0.5$ and $1$, respectively. The curves for $d/w=0.5$ and $d/w=1$ cross near a mean QBER of $15\%$; above this value the curve for $d/w=1$ flattens, because the diagonal basis leaks almost no information and the rectilinear basis can contribute at most $1/2$ bit per sifted bit. The comparison of the combined attack with the two separate attacks is presented in the next section.

\section{Comparison of the attacks and optimal displacement}
\label{sec:fixedQ}

In this section we compare the polarization, spatial and combined attacks. We first collect the closed-form results and compare the attacks at fixed probe strengths. Since the attacks then produce different error rates, we next compare them at a fixed mean QBER, which is the situation that Alice and Bob face. Finally, we determine the displacement that minimizes Eve's worst-case information and evaluate the corresponding secret fraction.

\subsection{Closed-form results and comparison at fixed probe strengths}
\label{sub:fixedS}

\begin{figure}[H]
\centering
\panel{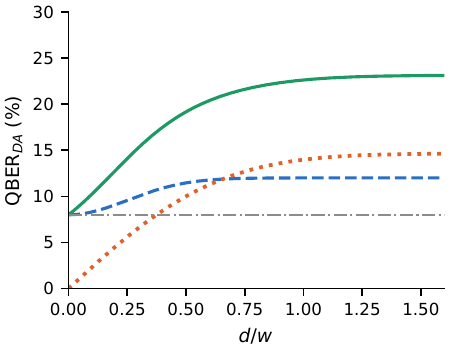}\hfill
\panel{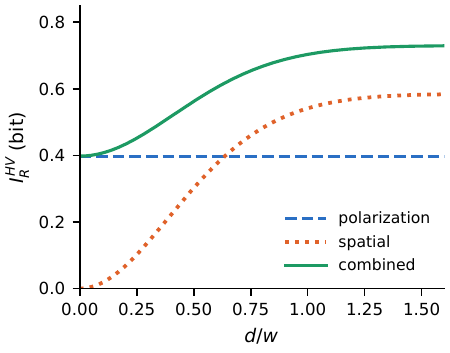}\hfill
\panel{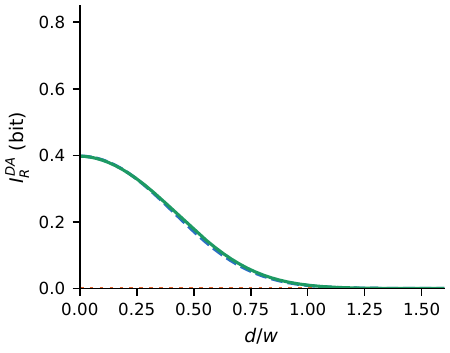}
\caption{Comparison of the attacks at fixed probe strengths $S=0.4$ and $\varphi=\pi/4$ versus $d/w$, for the polarization (dashed), spatial (dotted) and combined (solid) attacks, from the expressions of Table~\ref{tab:formulas}. (a) Diagonal-basis QBER; the horizontal dash-dotted line marks the rectilinear-basis QBER, $S^2/2$, of the polarization and combined attacks. (b) Rectilinear-basis R\'enyi information. (c) Diagonal-basis R\'enyi information.}
\label{fig:fixedS}
\end{figure}

Table~\ref{tab:formulas} collects the error rates and the R\'enyi information in the two bases for the three attacks. Table~\ref{tab:fixedS} and Fig.~\ref{fig:fixedS} evaluate them for the fixed probe strengths $S=0.4$ and $\varphi=\pi/4$.

\begin{table}[H]
\caption{Error rates and R\'enyi information per basis for the three attacks, as functions of the probe strengths $S$ and $\varphi$ and of the displacement $d$. Notation: $\gz=e^{-2d^2/w^2}$, $\eo=\erf(\sqrt2d/w)$, $\D_p=2\sqrt2\,S\sqrt{1-S^2}/(2-S^2)$, $\D_s=\eo\sin\varphi$, $Q_p=(3-\gz^4)S^2/4$ and $Q_s=\eo\sin^2(\varphi/2)$.}
\label{tab:formulas}
\renewcommand{\arraystretch}{1.5}
\centering\small
\resizebox{\ifdim\width>\textwidth\textwidth\else\width\fi}{!}{%
\begin{tabular}{lcccc}
\hline
Attack & $\Q_{HV}$ & $\Q_{DA}$ & $\IR^{HV}$ & $\IR^{DA}$\\
\hline
Polarization~\cite{sabogal2025} & $S^2/2$ & $Q_p$ & $\log_2(1+\D_p^2)$ & Eq.~\eqref{eq:ida_pol}\\
Spatial (this work) & $0$ & $Q_s$ & $\log_2(1+\D_s^2)$ & $0$\\
Combined (this work) & $S^2/2$ & $Q_p+Q_s-2Q_pQ_s$ & $\log_2(1+\D_p^2+\D_s^2-\D_p^2\D_s^2)$ & Eq.~\eqref{eq:comb_da}\\
\hline
\end{tabular}}

\end{table}

\begin{table}[H]
\caption{Error rates and R\'enyi information (bit) per basis for the fixed probe strengths $S=0.4$ and $\varphi=\pi/4$ and three displacements, evaluated from the expressions of Table~\ref{tab:formulas}.}
\label{tab:fixedS}
\centering\small
\resizebox{\ifdim\width>\textwidth\textwidth\else\width\fi}{!}{%
\begin{tabular}{clcccc}
\hline
$d/w$ & Attack & $\Q_{HV}$ & $\Q_{DA}$ & $\IR^{HV}$ & $\IR^{DA}$\\
\hline
\multirow{2}{*}{0} & Polarization & 0.0800 & 0.0800 & 0.3979 & 0.3979\\
 & Spatial & 0 & 0 & 0 & 0\\
\hline
\multirow{3}{*}{0.5} & Polarization & 0.0800 & 0.1146 & 0.3979 & 0.1714\\
 & Spatial & 0 & 0.1000 & 0.3022 & 0\\
 & Combined & 0.0800 & 0.1917 & 0.5623 & 0.1780\\
\hline
\multirow{3}{*}{1.0} & Polarization & 0.0800 & 0.1200 & 0.3979 & 0.0091\\
 & Spatial & 0 & 0.1398 & 0.5415 & 0\\
 & Combined & 0.0800 & 0.2262 & 0.7035 & 0.0102\\
\hline
\end{tabular}}

\end{table}

At $d=0$ the spatial probe has no effect, and the combined attack coincides with the polarization attack; for this reason Table~\ref{tab:fixedS} lists no combined row at $d=0$. Figure~\ref{fig:fixedS}(a) shows the diagonal-basis error rate. That of the polarization attack grows from $8\%$ to $12\%$ as $d$ increases, while that of the spatial attack grows from zero to about $14.6\%$. The combined attack follows the composition rule of Eq.~\eqref{eq:comb_qber} and reaches about $23\%$. The rectilinear-basis error rate is $S^2/2=8\%$ for the polarization and combined attacks at every $d$, and zero for the spatial attack. Figure~\ref{fig:fixedS}(b) shows the rectilinear-basis information. It does not depend on $d$ for the polarization attack, grows with $d$ for the spatial attack, and is larger than both for the combined attack, in accordance with Eq.~\eqref{eq:comb_hv}. Figure~\ref{fig:fixedS}(c) shows the diagonal-basis information. It decays with $d$ for the polarization attack, as $\gz^2$ in Eq.~\eqref{eq:ida_pol}, vanishes for the spatial attack, and lies slightly above the polarization curve for the combined attack. At fixed probe strengths the combined attack therefore always yields the most information, but it also produces the most errors. This comparison is thus not conclusive, and we turn to a comparison at a fixed error rate.

\subsection{Comparison at a fixed error rate}
\label{sub:fixedQ}

\begin{figure}[H]
\centering
\includegraphics[width=0.45\textwidth]{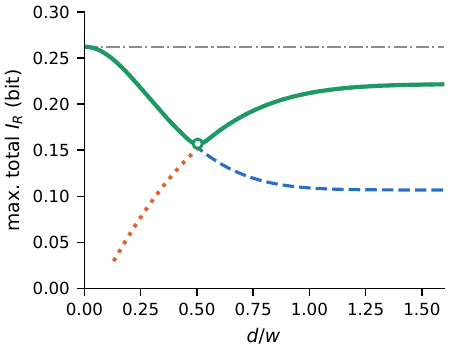}
\hspace{0.05\textwidth}
\includegraphics[width=0.45\textwidth]{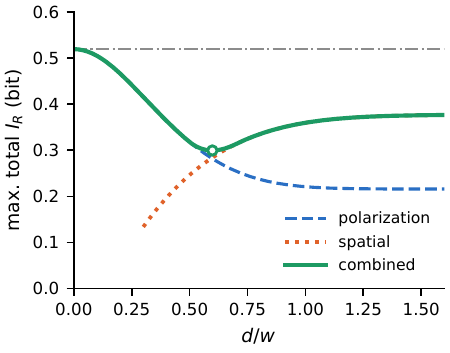}
\caption{Worst case at a fixed mean QBER versus $d/w$. Maximum total R\'enyi information of Eve at a mean QBER of $5\%$ (a) and $11\%$ (b), for the polarization (dashed), spatial (dotted) and combined (solid) attacks; the horizontal dash-dotted line is the value for standard BB84, and the open circle marks the minimum of the combined curve.}
\label{fig:fixedQ}
\end{figure}

The relevant question for Alice and Bob is how much information Eve can hold when a given QBER is observed. For each displacement we therefore compute the largest total R\'enyi information of Eq.~\eqref{eq:IRtot} under the constraint that the mean QBER of Eq.~\eqref{eq:Qtot} takes a prescribed value. For the polarization and spatial attacks the constraint fixes $S$ or $\varphi$, respectively. For the combined attack the maximum is taken over all pairs $(S,\varphi)$ compatible with the constraint, as in Fig.~\ref{fig:comb}. The results for mean QBERs of $5\%$ and $11\%$ are listed in Table~\ref{tab:fixedQ} and shown in Figs.~\ref{fig:fixedQ}(a) and \ref{fig:fixedQ}(b).

\begin{table}[H]
\caption{Maximum total R\'enyi information of Eve (bit per sifted bit) at a fixed mean QBER, for the polarization (Pol.), spatial and combined (Comb.) attacks; for the combined attack the maximum is taken over all pairs $(S,\varphi)$ compatible with the mean QBER. The column $\sqrt{1-\gz^2}$ is the upper bound of Eq.~\eqref{eq:bound}. The entry n/a indicates that the attack cannot produce the prescribed mean QBER with $\varphi\le\pi/2$.}
\label{tab:fixedQ}
\centering\small
\resizebox{\ifdim\width>\textwidth\textwidth\else\width\fi}{!}{%
\begin{tabular}{cccccccccc}
\hline
 & & & & \multicolumn{3}{c}{$\Q=5\%$} & \multicolumn{3}{c}{$\Q=11\%$}\\
\cline{5-7}\cline{8-10}
$d/w$ & $\gz$ & $\eo$ & $\sqrt{1-\gz^2}$ & Pol. & Spatial & Comb. & Pol. & Spatial & Comb.\\
\hline
0    & 1     & 0     & 0     & 0.262 & n/a   & 0.262 & 0.519 & n/a   & 0.519\\
0.25 & 0.882 & 0.383 & 0.470 & 0.218 & 0.077 & 0.218 & 0.442 & n/a   & 0.442\\
0.50 & 0.607 & 0.683 & 0.795 & 0.153 & 0.151 & 0.157 & 0.318 & 0.246 & 0.318\\
0.75 & 0.325 & 0.866 & 0.946 & 0.120 & 0.193 & 0.193 & 0.245 & 0.325 & 0.325\\
1.00 & 0.135 & 0.954 & 0.991 & 0.109 & 0.212 & 0.212 & 0.221 & 0.360 & 0.360\\
1.50 & 0.011 & 0.997 & 1.000 & 0.107 & 0.221 & 0.221 & 0.216 & 0.376 & 0.376\\
\hline
\end{tabular}}

\end{table}

The two separate attacks show opposite asymmetries. The polarization attack is independent of $d$ in the rectilinear basis and attenuated by $\gz$ in the diagonal basis, whereas the spatial attack takes error-free information from the rectilinear basis and produces errors only in the diagonal basis. As a result, the advantage of a large displacement is reversed once the spatial attack is taken into account. With increasing $d$, the information of the polarization attack at $\Q=11\%$ decreases from $0.519$ to $0.216$ bit. That of the spatial attack, which exists only for $\eo\ge4\,\Q$, increases towards the value $\tfrac12\log_2[1+8\,\Q\,(1-2\,\Q)]=0.377$ bit, which follows from Eqs.~\eqref{eq:sp_qtot} and \eqref{eq:sp_itot} with $\eo=1$ and is reached when the two beams are completely separated. The polarization and spatial curves cross at $d/w\simeq0.51$ for $\Q=5\%$ and at $d/w\simeq0.59$ for $\Q=11\%$.

Away from the crossing, Eve's best combined strategy is practically one of the two separate attacks, as Table~\ref{tab:fixedQ} shows. Near the crossing a combination is slightly better. At $d/w=0.5$ and $\Q=5\%$, for example, the optimal combined attack has $S=0.217$ and $\varphi=0.525$ and gives $\IR=0.157$ bit, compared with $0.153$ and $0.151$ bit for the polarization and spatial attacks alone.

\subsection{Optimal displacement and secret fraction}
\label{sub:optimal}

If Alice and Bob guard against the worst of these attacks, the relevant quantity is the combined curve in Figs.~\ref{fig:fixedQ}(a) and \ref{fig:fixedQ}(b). It decreases with $d$ as long as the polarization attack dominates and increases again once the spatial attack takes over. Eve's worst-case information is therefore minimized at a finite displacement, marked by the open circles: at $d/w\approx0.50$ for $\Q=5\%$, where it equals $0.157$ bit, and at $d/w\approx0.60$ for $\Q=11\%$, where it equals $0.300$ bit. These values remain well below those of standard BB84 under the entangling-probe attack, $0.262$ and $0.519$ bit, shown by the dash-dotted lines. Decoherence-assisted QKD therefore keeps a clear advantage against this enlarged family of attacks, which is largest when the displacement is chosen near the optimum rather than as large as possible.

\begin{figure}[H]
\centering
\includegraphics[width=0.45\textwidth]{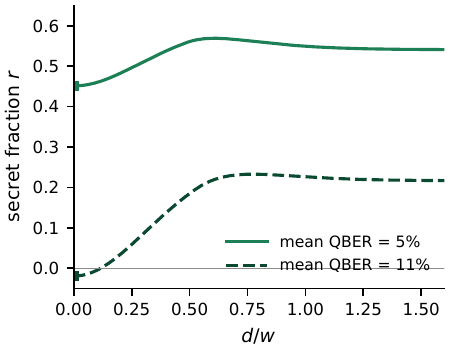}
\caption{Worst-case secret fraction as a function of the displacement $d/w$, minimized over the combined attacks at a fixed mean QBER. The solid and dashed curves correspond to mean QBERs of $5\%$ and $11\%$, respectively, with $f_{\rm EC}=1$. The squares at $d=0$ indicate the corresponding values for standard BB84.}
\label{fig:secret}
\end{figure}

The same conclusion holds for the secret fraction. In the decoherence-assisted scheme the two bases are not equivalent: as Eqs.~\eqref{eq:qhv_pol}, \eqref{eq:qda_pol}, \eqref{eq:sp_qhv}, \eqref{eq:sp_qber}, \eqref{eq:comb_qhv} and \eqref{eq:comb_qber} show, the QBER and the R\'enyi information generally differ between the rectilinear and diagonal bases. They are therefore determined separately for each basis, and the secret fraction of Eq.~\eqref{eq:keyrate} is evaluated per basis and then averaged,
\begin{equation}
r=1-\frac12\sum_{\beta\in\{HV,DA\}}\big[f_{\rm EC}\,h(\Q_\beta)+\IR^{\beta}\big].
\label{eq:keyrate_avg}
\end{equation}
Figure~\ref{fig:secret} shows this secret fraction for $f_{\rm EC}=1$, minimized over the combined attacks at a fixed mean QBER.

At $\Q=5\%$, the worst-case secret fraction rises from $0.451$ for standard BB84 to a maximum of $0.569$ at $d/w\approx0.61$ and then decreases slowly to $0.541$ for large $d$. At $\Q=11\%$, where Eq.~\eqref{eq:keyrate} gives no key for standard BB84 under the entangling-probe attack ($r=-0.019$), the scheme yields up to $r=0.233$ at $d/w\approx0.77$. The maximum of $r$ is flatter and lies at a somewhat larger displacement than the minimum of $\IR$. The reason is that the spatial attack concentrates its errors in one basis, and such an asymmetric distribution of errors is cheaper to correct than a symmetric one with the same mean.

\section{Conclusions}
\label{sec:conclusion}

We have shown that in decoherence-assisted QKD the transverse spatial mode, introduced as a controllable environment that protects the diagonal basis, also acts as a side channel for the rectilinear basis. This is not a flaw of a particular implementation but a consequence of the mechanism itself. The dephasing is generated by entangling the polarization with the position, and the coherence that this removes from the polarization qubit reappears as which-path information in the channel. An eavesdropper who is restricted to the polarization sees only the first half of this trade-off, and for her a larger displacement is always worse. An eavesdropper who can also address the spatial mode sees the second half as well. We have proposed a knife-edge entangling probe that exploits this path information, derived the error rates and the R\'enyi information in both bases for this probe and for its combination with the polarization probe, and bounded the rectilinear-basis information of any purely spatial attack by a duality relation. The practical consequence is that the displacement is a parameter to be optimized. Within the family of attacks considered, a displacement of roughly half a beam waist minimizes Eve's information and keeps it at about $60\%$ of the value for standard BB84 at the same QBER, and the worst-case secret fraction is largest at a similar displacement. In other words, the decoherence-assisted protocol of Ref.~\citenum{sabogal2025}, whose advantage had been established only against polarization attacks, keeps a clear security advantage over standard BB84 even when Eve is allowed to attack the spatial mode with the knife-edge probe, alone or in combination with the polarization probe. At a mean QBER of $11\%$, for instance, her worst-case information is $0.300$ bit at the optimal displacement against $0.519$ bit for standard BB84, and the worst-case secret fraction reaches $0.233$, at a somewhat larger displacement, whereas standard BB84 yields no key. This advantage is smaller than the one found against the polarization probe alone, which is why the displacement has to be chosen with the spatial attack in mind.

The analysis also suggests how the legitimate parties can respond. First, the error rates in the two bases, which the protocol already estimates separately, carry a signature of the attack. The polarization probe produces a diagonal-basis error rate between one and one and a half times the rectilinear-basis error rate, whereas the spatial probe produces errors in the diagonal basis only. A diagonal-basis error rate that exceeds the rectilinear-basis error rate by more than this factor therefore indicates that the spatial degree of freedom is being manipulated, and this test can be added to parameter estimation at no cost. Second, the set of displacements should be chosen around the optimum identified here rather than in the regime of displacements much larger than the beam waist, where the two beams are separated and the scheme reduces to a path encoding that is fully readable in the channel. Third, Bob could replace the bucket detectors by a spatially filtered detection, for example by coupling into a single-mode fibre matched to the transverse mode. The components truncated by the knife edge would then be partly rejected, which would convert some of Eve's undetected information into loss or into detectable errors. A quantitative treatment of such mode-selective detection is left for future work.

Several limitations should be kept in mind. The security statements made here concern individual attacks within a specific family and are not a general security proof. In particular, the knife-edge interaction is a simple and physically motivated choice, and we have not shown that it is the optimal spatial attack at a given error rate. The duality bound limits what any purely spatial attack can learn about the rectilinear basis, but it does not by itself fix the disturbance such an attack must cause. Following Refs.~\citenum{slutsky1998,brandt2005,sabogal2025}, we have quantified Eve's knowledge by the R\'enyi information of the minimum-error measurement, and the secret fractions quoted are asymptotic values for ideal single-photon sources, lossless channels and error correction at the Shannon limit. Collective and coherent attacks~\cite{devetak2005,renner2005}, finite-key effects, channel loss and multi-photon pulses~\cite{scarani2009,xu2020} are outside the scope of this work, and so is the experimental realization of a non-destructive half-plane interaction, which faces the same difficulties as the C-NOT probe~\cite{shapiro2006,kim2007}.

More generally, a similar trade-off can be expected in other protocols that seek to improve security by entangling the degree of freedom that carries the information with another degree of freedom of the same photon. Coherence that is hidden from an eavesdropper in the first degree of freedom may then become accessible in the second, and a security analysis of such protocols would benefit from including both.

\section*{Funding}

This research received no external funding.

\section*{Author contributions}

O. Y. M. performed the calculations, prepared the figures, and wrote the initial draft of the manuscript. H. M. contributed to the development of the theoretical framework, the interpretation and analysis of the results, and the critical revision of the manuscript. Both authors reviewed and approved the final version of the manuscript.

\section*{Additional information}

\textbf{Competing interests} The authors declare no competing interests.

\section*{Data availability}

All data generated or analysed during this study are included in this published article.

\bibliographystyle{naturemag}
\bibliography{refs}

\begin{thebibliography}{10}
\expandafter\ifx\csname url\endcsname\relax
  \def\url#1{\texttt{#1}}\fi
\expandafter\ifx\csname urlprefix\endcsname\relax\def\urlprefix{URL }\fi
\providecommand{\bibinfo}[2]{#2}
\providecommand{\eprint}[2][]{\url{#2}}

\bibitem{bennett1984}
\bibinfo{author}{Bennett, C.~H.} \& \bibinfo{author}{Brassard, G.}
\newblock \bibinfo{title}{Quantum cryptography: Public key distribution and coin tossing}.
\newblock \emph{\bibinfo{journal}{Theoretical Computer Science}} \textbf{\bibinfo{volume}{560}}, \bibinfo{pages}{7--11} (\bibinfo{year}{2014}).
\newblock \bibinfo{note}{Originally presented at the IEEE International Conference on Computers, Systems and Signal Processing, Bangalore, India, 1984}.

\bibitem{gisin2002}
\bibinfo{author}{Gisin, N.}, \bibinfo{author}{Ribordy, G.}, \bibinfo{author}{Tittel, W.} \& \bibinfo{author}{Zbinden, H.}
\newblock \bibinfo{title}{Quantum cryptography}.
\newblock \emph{\bibinfo{journal}{Rev. Mod. Phys.}} \textbf{\bibinfo{volume}{74}}, \bibinfo{pages}{145--195} (\bibinfo{year}{2002}).

\bibitem{scarani2009}
\bibinfo{author}{Scarani, V.} \emph{et~al.}
\newblock \bibinfo{title}{The security of practical quantum key distribution}.
\newblock \emph{\bibinfo{journal}{Rev. Mod. Phys.}} \textbf{\bibinfo{volume}{81}}, \bibinfo{pages}{1301--1350} (\bibinfo{year}{2009}).

\bibitem{shor2000}
\bibinfo{author}{Shor, P.~W.} \& \bibinfo{author}{Preskill, J.}
\newblock \bibinfo{title}{Simple proof of security of the {BB84} quantum key distribution protocol}.
\newblock \emph{\bibinfo{journal}{Phys. Rev. Lett.}} \textbf{\bibinfo{volume}{85}}, \bibinfo{pages}{441--444} (\bibinfo{year}{2000}).

\bibitem{renner2005}
\bibinfo{author}{Renner, R.}, \bibinfo{author}{Gisin, N.} \& \bibinfo{author}{Kraus, B.}
\newblock \bibinfo{title}{Information-theoretic security proof for quantum-key-distribution protocols}.
\newblock \emph{\bibinfo{journal}{Phys. Rev. A}} \textbf{\bibinfo{volume}{72}}, \bibinfo{pages}{012332} (\bibinfo{year}{2005}).

\bibitem{lo2014}
\bibinfo{author}{Lo, H.-K.}, \bibinfo{author}{Curty, M.} \& \bibinfo{author}{Tamaki, K.}
\newblock \bibinfo{title}{Secure quantum key distribution}.
\newblock \emph{\bibinfo{journal}{Nat. Photon.}} \textbf{\bibinfo{volume}{8}}, \bibinfo{pages}{595--604} (\bibinfo{year}{2014}).

\bibitem{xu2020}
\bibinfo{author}{Xu, F.}, \bibinfo{author}{Ma, X.}, \bibinfo{author}{Zhang, Q.}, \bibinfo{author}{Lo, H.-K.} \& \bibinfo{author}{Pan, J.-W.}
\newblock \bibinfo{title}{Secure quantum key distribution with realistic devices}.
\newblock \emph{\bibinfo{journal}{Rev. Mod. Phys.}} \textbf{\bibinfo{volume}{92}}, \bibinfo{pages}{025002} (\bibinfo{year}{2020}).

\bibitem{pirandola2020}
\bibinfo{author}{Pirandola, S.} \emph{et~al.}
\newblock \bibinfo{title}{Advances in quantum cryptography}.
\newblock \emph{\bibinfo{journal}{Adv. Opt. Photon.}} \textbf{\bibinfo{volume}{12}}, \bibinfo{pages}{1012--1236} (\bibinfo{year}{2020}).

\bibitem{nauerth2009}
\bibinfo{author}{Nauerth, S.}, \bibinfo{author}{F{\"u}rst, M.}, \bibinfo{author}{Schmitt-Manderbach, T.}, \bibinfo{author}{Weier, H.} \& \bibinfo{author}{Weinfurter, H.}
\newblock \bibinfo{title}{Information leakage via side channels in freespace {BB84} quantum cryptography}.
\newblock \emph{\bibinfo{journal}{New J. Phys.}} \textbf{\bibinfo{volume}{11}}, \bibinfo{pages}{065001} (\bibinfo{year}{2009}).

\bibitem{lamaslinares2007}
\bibinfo{author}{Lamas-Linares, A.} \& \bibinfo{author}{Kurtsiefer, C.}
\newblock \bibinfo{title}{Breaking a quantum key distribution system through a timing side channel}.
\newblock \emph{\bibinfo{journal}{Opt. Express}} \textbf{\bibinfo{volume}{15}}, \bibinfo{pages}{9388--9393} (\bibinfo{year}{2007}).

\bibitem{wang2021leaky}
\bibinfo{author}{Wang, W.}, \bibinfo{author}{Tamaki, K.} \& \bibinfo{author}{Curty, M.}
\newblock \bibinfo{title}{Measurement-device-independent quantum key distribution with leaky sources}.
\newblock \emph{\bibinfo{journal}{Scientific Reports}} \textbf{\bibinfo{volume}{11}}, \bibinfo{pages}{1678} (\bibinfo{year}{2021}).

\bibitem{sajeed2021security}
\bibinfo{author}{Sajeed, S.} \emph{et~al.}
\newblock \bibinfo{title}{An approach for security evaluation and certification of a complete quantum communication system}.
\newblock \emph{\bibinfo{journal}{Scientific Reports}} \textbf{\bibinfo{volume}{11}}, \bibinfo{pages}{5110} (\bibinfo{year}{2021}).

\bibitem{sushchev2025vulnerabilities}
\bibinfo{author}{Sushchev, I.} \emph{et~al.}
\newblock \bibinfo{title}{Realistic vulnerabilities of decoy-state quantum key distribution}.
\newblock \emph{\bibinfo{journal}{Scientific Reports}} \textbf{\bibinfo{volume}{15}}, \bibinfo{pages}{44820} (\bibinfo{year}{2025}).

\bibitem{fuchs1997}
\bibinfo{author}{Fuchs, C.~A.}, \bibinfo{author}{Gisin, N.}, \bibinfo{author}{Griffiths, R.~B.}, \bibinfo{author}{Niu, C.-S.} \& \bibinfo{author}{Peres, A.}
\newblock \bibinfo{title}{Optimal eavesdropping in quantum cryptography. {I}. {I}nformation bound and optimal strategy}.
\newblock \emph{\bibinfo{journal}{Phys. Rev. A}} \textbf{\bibinfo{volume}{56}}, \bibinfo{pages}{1163--1172} (\bibinfo{year}{1997}).

\bibitem{slutsky1998}
\bibinfo{author}{Slutsky, B.~A.}, \bibinfo{author}{Rao, R.}, \bibinfo{author}{Sun, P.-C.} \& \bibinfo{author}{Fainman, Y.}
\newblock \bibinfo{title}{Security of quantum cryptography against individual attacks}.
\newblock \emph{\bibinfo{journal}{Phys. Rev. A}} \textbf{\bibinfo{volume}{57}}, \bibinfo{pages}{2383--2398} (\bibinfo{year}{1998}).

\bibitem{brandt2005}
\bibinfo{author}{Brandt, H.~E.}
\newblock \bibinfo{title}{Quantum-cryptographic entangling probe}.
\newblock \emph{\bibinfo{journal}{Phys. Rev. A}} \textbf{\bibinfo{volume}{71}}, \bibinfo{pages}{042312} (\bibinfo{year}{2005}).

\bibitem{shapiro2006}
\bibinfo{author}{Shapiro, J.~H.} \& \bibinfo{author}{Wong, F. N.~C.}
\newblock \bibinfo{title}{Attacking quantum key distribution with single-photon two-qubit quantum logic}.
\newblock \emph{\bibinfo{journal}{Phys. Rev. A}} \textbf{\bibinfo{volume}{73}}, \bibinfo{pages}{012315} (\bibinfo{year}{2006}).

\bibitem{kim2007}
\bibinfo{author}{Kim, T.}, \bibinfo{author}{{Stork genannt Wersborg}, I.}, \bibinfo{author}{Wong, F. N.~C.} \& \bibinfo{author}{Shapiro, J.~H.}
\newblock \bibinfo{title}{Complete physical simulation of the entangling-probe attack on the {B}ennett-{B}rassard 1984 protocol}.
\newblock \emph{\bibinfo{journal}{Phys. Rev. A}} \textbf{\bibinfo{volume}{75}}, \bibinfo{pages}{042327} (\bibinfo{year}{2007}).

\bibitem{bennett1995}
\bibinfo{author}{Bennett, C.~H.}, \bibinfo{author}{Brassard, G.}, \bibinfo{author}{Cr{\'e}peau, C.} \& \bibinfo{author}{Maurer, U.~M.}
\newblock \bibinfo{title}{Generalized privacy amplification}.
\newblock \emph{\bibinfo{journal}{IEEE Trans. Inf. Theory}} \textbf{\bibinfo{volume}{41}}, \bibinfo{pages}{1915--1923} (\bibinfo{year}{1995}).

\bibitem{lutkenhaus2000}
\bibinfo{author}{L{\"u}tkenhaus, N.}
\newblock \bibinfo{title}{Security against individual attacks for realistic quantum key distribution}.
\newblock \emph{\bibinfo{journal}{Phys. Rev. A}} \textbf{\bibinfo{volume}{61}}, \bibinfo{pages}{052304} (\bibinfo{year}{2000}).

\bibitem{sabogal2025}
\bibinfo{author}{Sabogal, D.~R.} \emph{et~al.}
\newblock \bibinfo{title}{Decoherence-assisted quantum key distribution}.
\newblock \emph{\bibinfo{journal}{Sci. Rep.}} \textbf{\bibinfo{volume}{15}}, \bibinfo{pages}{31258} (\bibinfo{year}{2025}).

\bibitem{salazar2015}
\bibinfo{author}{Salazar-Serrano, L.~J.}, \bibinfo{author}{Valencia, A.} \& \bibinfo{author}{Torres, J.~P.}
\newblock \bibinfo{title}{Tunable beam displacer}.
\newblock \emph{\bibinfo{journal}{Rev. Sci. Instrum.}} \textbf{\bibinfo{volume}{86}}, \bibinfo{pages}{033109} (\bibinfo{year}{2015}).

\bibitem{urrego2018}
\bibinfo{author}{Urrego, D.~F.} \emph{et~al.}
\newblock \bibinfo{title}{Implementation and characterization of a controllable dephasing channel based on coupling polarization and spatial degrees of freedom of light}.
\newblock \emph{\bibinfo{journal}{Opt. Express}} \textbf{\bibinfo{volume}{26}}, \bibinfo{pages}{11940} (\bibinfo{year}{2018}).

\bibitem{jaeger1995}
\bibinfo{author}{Jaeger, G.}, \bibinfo{author}{Shimony, A.} \& \bibinfo{author}{Vaidman, L.}
\newblock \bibinfo{title}{Two interferometric complementarities}.
\newblock \emph{\bibinfo{journal}{Phys. Rev. A}} \textbf{\bibinfo{volume}{51}}, \bibinfo{pages}{54--67} (\bibinfo{year}{1995}).

\bibitem{englert1996}
\bibinfo{author}{Englert, B.-G.}
\newblock \bibinfo{title}{Fringe visibility and which-way information: an inequality}.
\newblock \emph{\bibinfo{journal}{Phys. Rev. Lett.}} \textbf{\bibinfo{volume}{77}}, \bibinfo{pages}{2154--2157} (\bibinfo{year}{1996}).

\bibitem{helstrom1967}
\bibinfo{author}{Helstrom, C.~W.}
\newblock \bibinfo{title}{Detection theory and quantum mechanics}.
\newblock \emph{\bibinfo{journal}{Inf. Control}} \textbf{\bibinfo{volume}{10}}, \bibinfo{pages}{254--291} (\bibinfo{year}{1967}).

\bibitem{rastegin2016}
\bibinfo{author}{Rastegin, A.~E.}
\newblock \bibinfo{title}{On conclusive eavesdropping and measures of mutual information in quantum key distribution}.
\newblock \emph{\bibinfo{journal}{Quantum Inf. Process.}} \textbf{\bibinfo{volume}{15}}, \bibinfo{pages}{1225--1239} (\bibinfo{year}{2016}).

\bibitem{nielsen2010}
\bibinfo{author}{Nielsen, M.~A.} \& \bibinfo{author}{Chuang, I.~L.}
\newblock \emph{\bibinfo{title}{Quantum Computation and Quantum Information}} (\bibinfo{publisher}{Cambridge University Press}, \bibinfo{address}{Cambridge}, \bibinfo{year}{2010}), \bibinfo{edition}{10th anniversary} edn.

\bibitem{devetak2005}
\bibinfo{author}{Devetak, I.} \& \bibinfo{author}{Winter, A.}
\newblock \bibinfo{title}{Distillation of secret key and entanglement from quantum states}.
\newblock \emph{\bibinfo{journal}{Proc. R. Soc. A}} \textbf{\bibinfo{volume}{461}}, \bibinfo{pages}{207--235} (\bibinfo{year}{2005}).

\end{thebibliography}

\end{document}